\documentclass{article}
\usepackage[T1]{fontenc}        % needed for the diacritics in "Kov\'a\v cik"
\usepackage{graphicx} % Required for inserting images
\usepackage{amsmath}
\usepackage{amssymb}
\usepackage{xcolor}
\usepackage{authblk}            % \author[a]{...} + \affil[a]{...}
\usepackage[hidelinks]{hyperref}

\newcommand{\AdS}{\mathrm{AdS}}
\newcommand{\Tm}{\mathcal{T}}   % transfer matrix of the transition region
\newcommand{\That}{\hat{\mathcal{T}}}

\providecommand{\acknowledgments}{\section*{Acknowledgments}}

\title{Greybody factors for extremal regular black holes}

\author[a]{S. Ková\v{c}ik}
\affil[a]{Faculty of Mathematics, Physics and Informatics, Comenius University,
Mlynsk\'a dolina F2, 842 48 Bratislava, Slovakia}

\date{December 2026}

\begin{document}

\maketitle

\begin{abstract}
Regular black holes replace the central singularity by a dispersed matter source of the size of the fundamental length scale of the underlying theory. When the mass of such an object approaches the fundamental mass scale, the two horizons merge, the surface gravity vanishes and the near-horizon geometry becomes $\AdS_2\times S^2$. We compute the greybody factors of such extremal regular black holes by matched asymptotic expansion across the throat, the transition and the far region. We find that for every mode with $\ell>0$ the low-frequency transmission probability follows an anomalous power law, $\Gamma_{s,\ell}\propto(\omega r_{0})^{2(\mu_\ell+\nu_{s,\ell})}$, in which the exponent is the sum of two scaling indices: $\mu_\ell=\ell+\tfrac12$, contributed by the asymptotically flat region, and $\nu_{s,\ell}$, contributed by the $\AdS_2$ throat and controlled by the dimensionless ratio $L_{2}/r_{0}$ of the throat radius to the horizon radius. In contrast to the mass, the radius or the peak temperature, which are all simply proportional to the fundamental scale and therefore carry no model information, this ratio differs from model to model: it equals $1$ for the Hayward and extremal Reissner--Nordstr\"om metrics, $\sqrt{3/2}$ for Bardeen, and $1.202276$ for the exponential source considered here. The scaling exponent therefore provides, in principle, an observable that distinguishes between regular black hole models. We also obtain the numerical prefactors, and verify both by direct numerical integration of the master equation, which reproduces the exponents to within $2.4\times10^{-4}$ and the prefactors to a few tenths of a per cent.
\end{abstract}

\noindent\textit{Keywords}: regular black holes, greybody factors, extremal
horizons, anti-de Sitter throat, black hole remnants, Hawking radiation

\vspace{1em}

\section{Introduction}

Regular black holes are a rather general prediction of theories beyond the general theory of relativity. Various effects prevent the formation of a perfect singularity, leaving one with a dispersed matter source instead \cite{Bardeen:1968,Dymnikova:1992ux,Hayward:2005gi,Nicolini:2005vd}; see \cite{Ansoldi:2008jw,Nicolini:2008aj} for reviews.

Typically, this effect is small; the size of the blurred singularity is of the order of the fundamental length scale of the given theory, which is the Planck scale in many cases. For the behaviour of astronomical black holes, either stellar or supermassive, these corrections are negligible. They become prominent for black holes whose size approaches the fundamental scale.

Such black holes have been --- and in many cases are still being --- neglected from considerations. This is due to the Hawking radiation effect \cite{Hawking:1975vcx}. The curvature of spacetime causes radiation from the horizon detectable by a distant observer. This is, in first approximation, a black-body radiation with a temperature inversely proportional to the black hole mass. That means that microscopic black holes evaporate rapidly, at least in this standard picture.

A more detailed look warrants some correction. Firstly, black holes have greybody factors that can affect late-time evaporation processes \cite{Page:1976df,Harmark:2007jy}. Secondly, for regular black holes, the temperature profile is modified: when the radius approaches the fundamental scale (or the black hole mass approaches the fundamental mass scale), the temperature abruptly vanishes rather than growing indefinitely. One is left with a frozen remnant of the fundamental proportions.

If the fundamental scale is the Planck scale, the resulting object has a geometric cross-section of a Planck area and the Planck mass. In other words, it is nearly impossible to interact with and still has a considerable mass at least for a particle scale. A modest concentration of such minimal black holes would have a considerable gravitational footprint while being nearly undetectable by any methods. This consideration makes microscopic black holes a viable dark matter candidate \cite{Carr:2020xqk,Green:2020jor}. A reasonable estimate for their formation (and evaporation) was at the end of the inflationary era \cite{Kovacik:2021qms}.

Various works concerned the computation of the greybody factors for different regular black hole models; however, only the non-extremal case was considered. Here, we focus on the greybody factors for minimal black holes. For those, the first derivative of $f=-g_{00}$ vanishes --- and so do the surface gravity and the Hawking temperature --- so the near-horizon behaviour is dictated by the second derivative. The geometry there is that of $\AdS_{2}\times S^{2}$ \cite{Bertotti:1959pf,Robinson:1959ev}.

The consequence is an anomalous low-frequency scaling law, and the mechanism behind it is simple enough to state in one sentence. The effective potential falls off as $1/r_*^2$ at \emph{both} ends of the radial line, but with different coefficients: in the throat the coefficient is fixed by the $\AdS_{2}$ geometry and defines an index $\nu$, while in the asymptotically flat region it is fixed by the centrifugal term alone and defines $\mu=\ell+\tfrac12$. A wave crossing from one end to the other is suppressed once by each, and the greybody factor acquires the exponent $2(\mu+\nu)$. Only $\nu$ carries information about the matter source; this is what makes it useful. The same mechanism --- an $\AdS_{2}$ throat whose conformal weight controls the low-frequency exponent --- is responsible for the critical exponents of extremal Kerr perturbations \cite{Gralla:2017lto,Gralla:2018xzo}.

This is valuable because other features of extremal regular black holes, such as their mass, are linearly proportional to the fundamental scale, for which we know only the order estimate, so one cannot distinguish between various models. The exponent, by contrast, is a dimensionless number that can in principle be read off from the shape of a spectrum without knowing the fundamental scale at all.

\section{General setting}
We study the behaviour of radiation in a spherically symmetric background sourced by regular black holes
\begin{equation}
    ds^{2}=-f(r)\,dt^{2}+\frac{dr^{2}}{f(r)}+r^{2}d\Omega^{2},\qquad f(r)=1-\frac{2m(r)}{r}
\end{equation}
In a general setting, one can consider any sufficiently decreasing function of $m(r)$ as the matter source. We choose a particular form
\begin{equation} \label{mass}
    m(r)=m\Big[1-e^{-r/\lambda}\Big(\frac{r^{2}}{2\lambda^{2}}+\frac{r}{\lambda}+1\Big)\Big],
\end{equation}
that describes a regular point density as derived from a model of three-dimensional rotationally symmetric quantum space \cite{Kovacik:2017tlg}.

Depending on the value of $m$, there are either two, one or zero horizons, that is, points that have $f(r_0)=0$. We consider the case where there is one, as in this case the function $f(r)$ reaches a maximum at this point and the first derivative disappears, $f'(r_0)=0$. The behaviour is then in the leading approximation given by the second derivative
\begin{equation}
    f''(r_{0})=-\frac{2m''(r_{0})}{r_{0}}+\frac{2}{r_{0}^{2}}-\frac{2}{r_{0}^{2}}=-\frac{2m''(r_{0})}{r_{0}}.
\end{equation}

The near-horizon geometry with a natural coordinate $u=r-r_0$ takes the form of $\AdS_{2}\times S^{2}$
\begin{equation}
    ds^{2}\simeq-\kappa_{2}u^{2}dt^{2}+\frac{du^{2}}{\kappa_{2}u^{2}}+r_{0}^{2}d\Omega^{2},
\end{equation}
where $\kappa_2$ is the quadratic term in the near-horizon expansion of $f$, that is
\begin{equation} \label{f expansion}
    f = \kappa_2 u^2 \left(1 + c_3 u + \dots\right),
\end{equation}
and the $\AdS_{2}$ radius is $L_2=\kappa_2^{-1/2}$.

\subsection{Why the model dependence survives}

Many properties of microscopic black holes depend only mildly on the model. If one considers three different regular matter densities $\rho_1(r) \sim e^{-r/\lambda}$, $\rho_2(r) \sim e^{-r^2/\lambda^2}$ and $\rho_3(r) \sim e^{-r^3/\lambda^3}$, as motivated by different physics \cite{Kovacik:2017tlg,Nicolini:2005vd,Dymnikova:1992ux}, the mass of the minimal black hole is of order $\lambda$ in all cases, and other observables such as the temperature profile or the minimal radius are of the same order as well.

This is, on the one hand, nice --- different models lead to similar predictions, which makes those predictions robust. On the other hand, if we were able to probe these properties, we would not be able to distinguish between the models. The quantity that does distinguish them is the dimensionless ratio
\begin{equation} \label{ratio}
    \frac{L_{2}}{r_{0}},\qquad L_2^2 = - \frac{r_0}{m''(r_0)} ,
\end{equation}
and, as we show below, it enters the greybody factors as an exponent rather than as a prefactor. This is the main result of the paper.

Here $m(r)=\int_0^r \rho(r')\, 4 \pi r'^2 dr'$ is the Misner--Sharp mass function, whose limit $m(\infty)$ is the ADM mass, and $r_0$ is the minimal black hole radius. In some models $f(r)$ is specified directly, for example by Hayward \cite{Hayward:2005gi} or Bardeen \cite{Bardeen:1968}. Table \ref{tab:models} collects $L_2/r_0$ for those two and for the three densities above, together with extremal Reissner–Nordström and Schwarzschild for reference.

\begin{table}
    \centering
    \begin{tabular}{|lccc|}
\hline
source & $r_0$ & $L_2/r_0$ & $p$ at $\ell=1$ \\
\hline
$\rho \propto e^{-r/\lambda}$      & $3.383634\,\lambda$ & $1.202276$                  & $6.5445$ \\
$\rho \propto e^{-(r/\lambda)^2}$  & $1.511219\,\lambda$ & $0.882581$                  & $5.6892$ \\
$\rho \propto e^{-(r/\lambda)^3}$  & $1.239390\,\lambda$ & $0.734081$                  & $5.3046$ \\
$f  =1-\dfrac{2Mr^2}{r^3+2M\lambda_{\rm H}^2}$   & $\sqrt{3}\,\lambda_{\rm H}$ & $1$ (exact)      & $6$      \\[2pt]
$f = 1- \dfrac{2Mr^2}{(r^2+q^2)^{3/2}}$          & $\sqrt{2}\,q$       & $\sqrt{3/2} \simeq 1.224745$ & $6.6056$ \\[2pt]
\hline
extremal Reissner--Nordstr\"om     & $M$                 & $1$ (exact)                 & $6$      \\
Schwarzschild                      & ---                 & ---                         & $4$      \\
\hline
    \end{tabular}
    \caption{The dimensionless ratio $L_{2}/r_{0}$ at extremality for several regular black hole models, and the resulting scalar $\ell=1$ exponent $p=2(\mu_\ell+\nu_{0,\ell})$ of \eqref{nu} and \eqref{mu}. The first three rows are defined through the matter density $\rho(r)$ and \eqref{mass}; the Hayward and Bardeen rows are defined through the metric function $f(r)$ directly, with $\lambda_{\rm H}$ and $q$ the respective regularisation lengths. The last two rows are given for reference: extremal Reissner--Nordstr\"om shares the $\AdS_{2}\times S^{2}$ throat and hence the same exponent as Hayward, while Schwarzschild is not extremal and follows the usual $p=2\ell+2$ law.}
    \label{tab:models}
\end{table}

\subsection{The master equation and the three regions}

The behaviour of waves in a curved spacetime is governed by the master equation \cite{Regge:1957td,Zerilli:1970se,Teukolsky:1973ha,Chandrasekhar:1985kt}
\begin{equation}
  \frac{d^{2}\psi_{s\ell}}{dr_{*}^{2}}+\Big[\omega^{2}-V_{s,\ell}(r)\Big]\psi_{s\ell}=0,
  \qquad
  \frac{dr_{*}}{dr}=\frac{1}{f(r)} ,
  \label{eq:master}
\end{equation}
where $V$ is the potential depending on the type of radiation considered; we will provide more details in later sections. The tortoise coordinate $r_{*}$ is a natural choice in the context, as it spans the entire real line with the value of $-\infty$ at the horizon.

The cross-section is given by the expression
\begin{equation}
  \sigma_{\mathrm{abs}}(\omega)=\frac{\pi}{\omega^{2}}\sum_{\ell\ge s}(2\ell+1)\,\Gamma_{s,\ell}(\omega),
  \label{eq:sigma}
\end{equation}
where
\begin{equation} \label{gamma}
  \Gamma_{s,\ell}(\omega)=\frac{|T|^{2}}{|A_{\mathrm{in}}|^{2}}
  =1-\left|\frac{A_{\mathrm{out}}}{A_{\mathrm{in}}}\right|^{2}
\end{equation}
and $A$ are the amplitudes of the incoming and outgoing waves.

As stated here, the set of equations is rather standard. However, the choice of $f(r)$ and, most importantly, its near-horizon behaviour alters the results significantly, leaving an imprint of the minimal regular black hole. Usually one solves \eqref{eq:master} numerically; since we are interested in the scaling laws, we instead track an approximate analytical solution. The radial line is split into three regions, in each of which a different term of \eqref{eq:master} may be dropped, and the solutions are glued together by the Van Dyke matching principle:

\begin{itemize}
  \item \textbf{Region I, the throat.} Here $f\simeq\kappa_2u^2$ and the potential falls off as $(\nu^2-\tfrac14)/r_*^2$. Both $\omega^2$ and the potential are kept, and the solutions are Bessel functions. The region extends inwards from $u\simeq0.2\,r_0$ to the horizon, that is over $r_*\lesssim-8\,r_0$.
  \item \textbf{Region II, the transition.} Here the potential is near its maximum and $\omega^{2}$ may be dropped. The region extends over $|r_*|\lesssim1/\omega$ and therefore \emph{grows} as $\omega\to0$.
  \item \textbf{Region III, the far zone.} Here $f\simeq1$ and the potential falls off as $(\mu^2-\tfrac14)/r_*^2$. Both terms are kept again, and the solutions are spherical Bessel functions. The region extends outwards from $r\simeq7.6\,r_0$, that is $r_*\gtrsim9\,r_0$.
\end{itemize}

\begin{figure}[tbp]
    \centering
    \includegraphics[width=\linewidth]{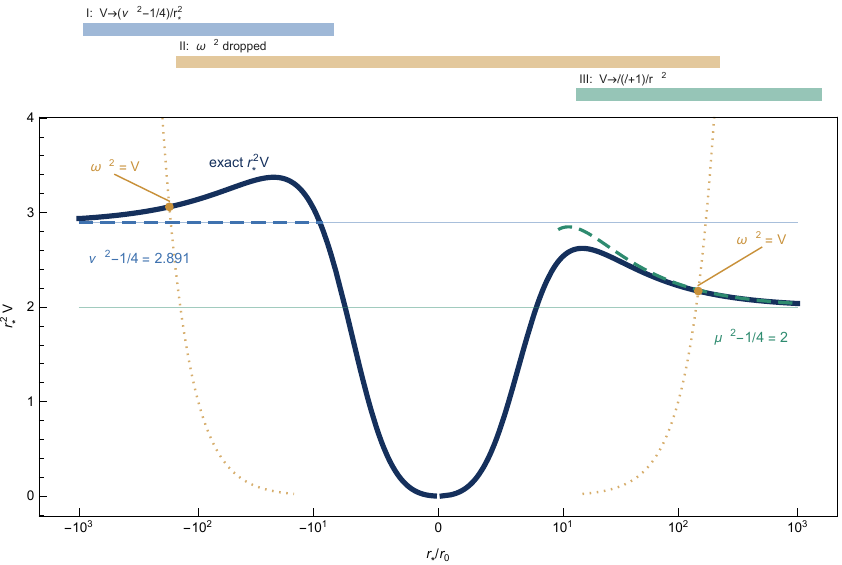}
    \caption{The effective potential of the scalar $\ell=1$ mode, multiplied
    by $r_*^{2}$, across the whole radial line (solid), together with the
    approximation used in each region (dashed). The horizontal axis is linear
    within $|r_*|<r_0$ and logarithmic outside it, so the throat lies on the
    left, the far zone on the right, and $r_*=0$ is the top of the barrier.
    Since $V$ falls off as $1/r_*^{2}$ at both ends, the product settles on a
    constant at each: on $\nu^{2}-\tfrac14$ in the throat, where
    $V\to(\nu^{2}-\tfrac14)/r_*^{2}$, and on $\mu^{2}-\tfrac14=\ell(\ell+1)$
    in the far zone, where $V\to\ell(\ell+1)/r^{2}$. The two scaling indices
    can therefore be read straight off the two levels, and the exponent in
    \eqref{gamma preview} is the sum of the corresponding $\mu$ and $\nu$ ---
    one from each end of the matching. For a scalar field the ratio of the two
    levels is exactly $(L_2/r_0)^2$, and that is the entire model dependence
    of the result. In region II no approximation is made to $V$; what is
    dropped is $\omega^{2}$, shown as the dotted curve for
    $\omega r_0 = 10^{-2}$, and the open circles mark where it meets the exact
    curve. The bars above the frame give the extent of each region: they
    \emph{overlap}, which is what makes the matched expansion possible. The
    two kinds of edge are not on the same footing. Those of region II are the
    condition $\omega^{2}=V$ under which its approximation is made, and they
    move outwards as $1/\omega$; those of regions I and III are geometric and
    $\omega$-independent, and are drawn where the corresponding approximation
    to $f$ --- by $\kappa_2u^{2}$ and by $1$ respectively --- holds to $20\%$.
    Nothing in the derivation depends on that last figure: the approximations
    degrade continuously and the regions have no sharp outer edge. The
    approach to the asymptotic levels is logarithmic, because
    $r_*=r+2M\ln r+\dots$ far from the black hole.}
    \label{fig:regions}
\end{figure}

Because region II grows without bound as $\omega\to0$ while regions I and III are fixed by the geometry, the two overlaps $8\,r_0\lesssim|r_*|\lesssim1/\omega$ are non-empty for any sufficiently small $\omega$, and that is what makes the matching possible. Figure \ref{fig:regions} shows the arrangement.

\subsection{Notation}

Table \ref{tab:notation} collects the symbols used throughout. The $\ell=0$ case
needs a route of its own, for a reason that is visible in \eqref{nu}: at
$\ell=0$ one has $\nu=\tfrac12$, the coefficient $\nu^{2}-\tfrac14$ of the
$1/x^{2}$ term vanishes identically, and the throat potential is governed by the
next term, which falls off as $1/x^{3}$. The monopole therefore has no
two-index structure at all, and its correction is analytic in $\omega r_{0}$
where that of the higher multipoles is not. It reproduces the standard answer
\begin{equation} \label{gamma zero}
    \Gamma_{0,0} = 4\,\omega^2 r_0^2\,\big[1+{\cal{O}}(\omega r_0)\big],
    \qquad \lim_{\omega\to0}\sigma_{0,0}=4\pi r_0^2 = A_H ,
\end{equation}
and serves as a check on the matching procedure; it is carried out in appendix \ref{app:l0}. The body of the paper treats $\ell>0$, where the new physics lies.

\begin{table}
    \centering
    \begin{tabular}{|lp{0.56\linewidth}|}
\hline
symbol & meaning \\
\hline
$r_0$, $u=r-r_0$                 & degenerate horizon radius; distance from it \\
$r_*$, $x=-r_*$                  & tortoise coordinate; its positive counterpart in the throat \\
$\kappa_2=\tfrac12 f''(r_0)$     & curvature of $f$ at the horizon \\
$L_2=\kappa_2^{-1/2}$            & $\AdS_2$ radius of the throat \\
$\nu_{s,\ell}$                   & throat scaling index, eq.\ \eqref{nu} \\
$\mu_{\ell}=\ell+\tfrac12$       & far-zone scaling index, eq.\ \eqref{mu} \\
$p=2(\mu+\nu)$                   & the greybody exponent \\
$c_{+}$, $c_{-}$                 & growing and decaying amplitudes, throat side of region II \\
$d_{+}$, $d_{-}$                 & the same, far side of region II \\
$\Tm$, $\That$                   & transfer matrix across region II; its dimensionless reduction \\
$a$, $b$                         & amplitudes of $rj_\ell$ and $ry_\ell$ in region III \\
\hline
    \end{tabular}
    \caption{Notation. Subscripts $g$ and $d$ on the entries of $\Tm$ label the \emph{growing} and \emph{decaying} solutions in the far part of region II, and $\pm$ labels the growing and decaying solutions on the throat side.}
    \label{tab:notation}
\end{table}

\section{\texorpdfstring{Greybody factors for $\ell>0$ waves}{Greybody factors for l>0 waves}}

We begin by stating the result:
\begin{equation} \label{gamma preview}
    \Gamma_{s,\ell}(\omega)=\frac{4\pi^{2}}{\Gamma(1+\mu)^{2}\,\Gamma(\nu)^{2}\,\That^{2}}
    \left(\frac{\omega r_{0}}{2}\right)^{2(\mu+\nu)}\big[1+o(1)\big] .
\end{equation}
Of the three symbols appearing here, $\mu_\ell=\ell+\tfrac12$ is fixed by the far region and carries no model dependence, $\nu_{s,\ell}$ is fixed by the $\AdS_2$ throat and is where the model enters, and $\That$ is a pure number that must be obtained numerically and is tabulated in table \ref{tab:Mhat}. The bracket is the relative correction. It vanishes as $\omega\to0$, but more
slowly than $\omega r_{0}$: direct integration of \eqref{eq:master} gives a local
logarithmic slope between $0.7$ and $0.85$ at $\omega r_{0}\simeq3\times10^{-4}$,
still drifting, so we do not assign it a power. The monopole of appendix
\ref{app:l0} behaves better in this respect, its transition region retaining
$\omega^{2}$ explicitly. The rest of this section derives \eqref{gamma preview}.

\subsection{The two indices}

The derivation follows the same line of reasoning as the $\ell=0$ case of appendix \ref{app:l0}, splitting and matching the solution across the three regions. The difference is the presence of the angular-momentum repulsion term, which in the throat becomes
\begin{equation}
    f\,\frac{\ell(\ell+1)}{r^{2}}\;\to\;\frac{L_{2}^{2}\,\ell(\ell+1)}{r_{0}^{2}}\frac{1}{x^{2}} ,
\end{equation}
so that up to ${\cal O}(x^{-2})$ the equation reads
\begin{equation} \label{wave equation l}
    \psi''+\Big[\omega^{2}-\frac{\nu^{2}-\tfrac14}{x^{2}}\Big]\psi=0 .
\end{equation}
The index $\nu$ is what carries the imprint of the $\AdS_{2}$ throat out to the far region,
\begin{equation} \label{nu}
    \nu_{\ell}^{2}=\tfrac14+\frac{L_{2}^{2}}{r_{0}^{2}}\,\ell(\ell+1) .
\end{equation}
The spin has dropped out, and at a degenerate horizon that is automatic rather
than accidental. For the massless scalar the exact potential is
$V=f[\ell(\ell+1)/r^{2}+f'/r]$, and the spin-dependent piece $f'/r$ vanishes at
$r_{0}$ precisely because $f'(r_{0})=0$ there; for the Maxwell field the
corresponding piece is absent for any static $f$. The two spins therefore share
one throat index, and only the centrifugal term survives in \eqref{nu}.
In the far region the same equation holds with the centrifugal term in place of the throat term, which defines
\begin{equation} \label{mu}
    \mu_{\ell}=\ell+\tfrac12,\qquad \mu_\ell^2-\tfrac14 = \ell(\ell+1) .
\end{equation}
Equation \eqref{nu} holds for the scalar and the Maxwell field, which propagate
on the fixed background as test fields; the Dirac field, also a test field, is
treated separately in section \ref{sec:dirac}. Figure \ref{fig:regions} shows
both indices as the two asymptotic levels of $r_*^2V$. While the scaling can be
obtained analytically, the numerical prefactor requires numerical integration.

We do not quote a gravitational exponent, and the reason is worth stating,
since the omission is not an oversight. An $s=2$ perturbation of the metrics
considered here is not a test field: the source is matter rather than vacuum or
a Maxwell field with a known stress tensor, so the axial sector does not reduce
to a single Regge--Wheeler equation but couples to the matter perturbations,
which requires a model for how the source responds. Nor does assuming the
vacuum form settle the matter. The Regge--Wheeler potential
$f[\ell(\ell+1)/r^{2}-6M/r^{3}]$ can be continued off Schwarzschild in
inequivalent ways --- $f[\ell(\ell+1)/r^{2}-f'/r+2(f-1)/r^{2}]$ and
$f[\ell(\ell+1)/r^{2}+3(f-1)/r^{2}]$ agree for $f=1-2M/r$ and differ exactly
where $f'(r_{0})=0$, giving $\nu^{2}-\tfrac14=(L_{2}/r_{0})^{2}[\ell(\ell+1)-2]$
and $(L_{2}/r_{0})^{2}[\ell(\ell+1)-3]$ respectively, hence $p=9.912$ or
$p=9.283$ at $\ell=2$. The difference is four orders of magnitude larger than
the precision of our numerics, so a gravitational exponent obtained this way
would be a statement about the chosen continuation and not about the
geometry. The coupled system is left for future work, as noted in the
conclusion.

\subsection{Near horizon}

Equation \eqref{wave equation l} can be solved, after the substitution $\psi (x)= \sqrt{x}\, \xi(\omega x)$, in terms of Bessel functions. The outgoing wave is absent at the horizon, and the incoming wave is specified by their combination, the Hankel function of the first kind,
\begin{equation} \label{psi_near}
    \psi_{\rm I}(x) = N \sqrt{x}\, H^{(1)}_\nu (\omega x) = N \sqrt{x}\left(J_\nu(\omega x)+i Y_\nu(\omega x)\right),
\end{equation}
where $N$ is a normalisation constant. This is the ingoing choice: for
$\omega x\gg1$, $\sqrt{x}H^{(1)}_{\nu}(\omega x)\propto e^{i\omega x}=e^{-i\omega r_*}$,
which with the $e^{-i\omega t}$ convention travels towards decreasing $r_*$, that is
into the throat. Nothing emerges from a horizon, so no admixture of $H^{(2)}_{\nu}$
is allowed, and it is this absence that leaves no freedom in the mixture of
$x^{1/2\pm\nu}$ found below. Expanding \eqref{psi_near} on the outer part of the
region, where $\omega x\ll1$, gives
\begin{equation} \label{near-out}
    \psi_{\rm I}\rightarrow N\left(\frac{(\omega/2)^{\nu}}{\Gamma(1+\nu)}\,x^{\frac12+\nu}
-\frac{i\,\Gamma(\nu)}{\pi}\Big(\frac{2}{\omega}\Big)^{\nu}x^{\frac12-\nu}\right).
\end{equation}

\subsection{Transition region}

Here we again begin at $\omega=0$. Near the horizon and far away from it we can make two different simplifications, which yield two different pairs of solutions.

Near the horizon, taking only the leading part of the potential,
\begin{equation}
    \psi''(x)=\frac{\nu^2-\tfrac14}{x^{2}}\,\psi(x),
\end{equation}
with the two solutions
\begin{equation} \label{transition-in}
    \psi_{II,\,\mbox{\scriptsize near}}(x)=c_{-}\, x^{1/2-\nu}+c_{+}\, x^{1/2+\nu}.
\end{equation}
Far from the horizon the equation instead takes the form
\begin{equation}
    \big(r^{2}f\,\phi'\big)'=\ell(\ell+1)\,\phi ,
\end{equation}
with the two solutions
\begin{equation}  \label{transition-out}
    \psi_{II,\,\mbox{\scriptsize far}}(r)=d_{-}\, r^{-\ell}+d_{+}\, r^{\ell+1}.
\end{equation}
Matching these is more difficult than in the $\ell=0$ case. However, the matrix that connects them does not depend on $\omega$, and is therefore not needed to obtain the scaling powers --- only the prefactor.

\subsection{Far region}

Here the equation simplifies due to $f\approx1$ to
\begin{equation}
    \psi''(r)+\left(\omega^2 - \frac{\ell(\ell+1)}{r^{2}}\right)\psi(r)=0,
\end{equation}
which is a Bessel equation with the solution
\begin{equation}
    \psi_{III}(r) = a\, r j_\ell (\omega r) +  b\, r y_\ell (\omega r),
\end{equation}
which at the inner side of the region, where $\omega r\ll1$, approximately goes as
\begin{equation} \label{far-in}
       \psi_{III}(r) \sim a \frac{\omega^\ell r^{\ell+1}}{(2\ell+1)!!}-b\,(2\ell-1)!! \frac{r^{-\ell}}{\omega^{\ell+1}} .
\end{equation}
At the outer side, where $\omega r\gg1$, the same two solutions become
$rj_{\ell}\to\sin\chi/\omega$ and $ry_{\ell}\to-\cos\chi/\omega$ with
$\chi=\omega r-\ell\pi/2$, so that
\begin{equation} \label{far-out}
    \psi_{III}(r)\;\to\;\frac{1}{\omega}\big(a\sin\chi-b\cos\chi\big)
    = A_{\rm in}e^{-i\chi}+A_{\rm out}e^{+i\chi}
\end{equation}
where
\begin{equation} \label{amps l}
        A_{\rm in}=\frac{ia-b}{2\omega},\quad A_{\rm out}=-\frac{ia+b}{2\omega} .
\end{equation}
The multipole enters only through the constant phase $\ell\pi/2$, so \eqref{amps l} is the
same as the monopole result \eqref{amps l0}: the angular momentum
shifts where the wave crests sit, not how much of the wave returns. Substituting
into \eqref{gamma} and using
$|ia\mp b|^{2}=|a|^{2}+|b|^{2}\pm2\,\mathrm{Im}(a\bar b)$,
\begin{equation} \label{gamma small b}
    \Gamma_{s,\ell}=\frac{4\,\mathrm{Im}(a\bar b)}{|a|^{2}+|b|^{2}+2\,\mathrm{Im}(a\bar b)}
    = -4\,\mathrm{Im}\,(b/a)+\mathcal{O}\big((b/a)^{2}\big) ,
\end{equation}
the second form applying because $|b/a|\ll1$. The next subsection shows that
$b/a$ is $\mathcal{O}\big((\omega r_{0})^{2\mu}\big)$ and is dominated by a
\emph{real} part, which carries no flux; only its imaginary part --- the part
$\Gamma$ measures --- carries the further suppression
$\mathcal{O}\big((\omega r_{0})^{2(\mu+\nu)}\big)$. The discarded
$\mathcal{O}\big((b/a)^{2}\big)$ therefore enters $\Gamma$ only at relative
order $(\omega r_{0})^{4\mu}$, far below the corrections indicated in
\eqref{gamma preview}. All of the $\ell$- and $s$-dependence of $\Gamma$ sits in
$b/a$, which the matching supplies.

\subsection{Matching}

Both powers in \eqref{gamma preview} are ratios of the \emph{same} pair of static
solutions of region II, read off at its two ends. Region II itself contributes only
$\omega$-independent numbers, so the entire frequency dependence is fixed by those
two readings.

\paragraph{The throat end, and where $\omega^{2\nu}$ comes from.}
The ingoing boundary condition is not a free choice of mixture: specifying
$H^{(1)}_{\nu}$ in \eqref{psi_near} fixes a particular combination of the two static
solutions $x^{1/2\pm\nu}$. Comparing \eqref{near-out} with \eqref{transition-in}
reads that combination off,
\begin{align}
    c_+ &= N\,\frac{(\omega/2)^{\nu}}{\Gamma(1+\nu)}, \label{cplus}\\
    c_- &= -N\,\frac{i\,\Gamma(\nu)}{\pi}\left(\frac{2}{\omega}\right)^\nu ,
    \label{cminus}
\end{align}
and only the following ratio enters the final result
\begin{equation} \label{q}
    q \;\equiv\; \frac{c_+}{c_-} \;=\; \frac{i\pi}{\Gamma(1+\nu)\,\Gamma(\nu)}
    \left(\frac{\omega}{2}\right)^{2\nu} .
\end{equation}
That it is only the ratio is forced, not assumed: $d_g$ and $d_d$ below are both
linear and homogeneous in $(c_+,c_-)$, so $d_d/d_g$ --- and with it $b/a$ and
$\Gamma$ --- cannot depend on the near-horizon solution in any other way. The
normalisation $N$ drops out with everything else, and whatever else region I
contains, the far zone sees the single complex number \eqref{q}. This is the whole
of region I's contribution, and two features of it matter.

First, the weight of the growing solution is $\omega^{2\nu}$, small precisely because
$\nu>0$. A wave arriving from infinity must climb into the throat against the
$(\nu^{2}-\tfrac14)/x^{2}$ barrier, and $\omega^{2\nu}$ is the price; the larger the
throat index, the steeper the price. This is the factor that the $\AdS_{2}$ geometry
imprints on the answer, and the only place the model enters.

Second, $q$ is purely imaginary, whereas the combination it corrects is real. Since
$\Gamma$ depends on $b/a$ only through its imaginary part, by
\eqref{gamma small b}, the term in \eqref{q} is not merely the leading
$\omega$-dependence from region I --- it is the only part of $\psi_{\rm I}$ that
transmits any flux at all. That is why the throat index, and nothing else about the
throat, reaches infinity.

\paragraph{The far end, and where $\omega^{2\mu}$ comes from.}
At the other end of region II the same pair of static solutions is converted into
the amplitudes of $rj_{\ell}$ and $ry_{\ell}$. Matching \eqref{transition-out} to
\eqref{far-in},
\begin{align}
    d_g &= \frac{a\, \omega^\ell}{(2\ell+1)!!}, \\
    d_d &= -\frac{b\,(2\ell-1)!!}{\omega^{\ell+1}},
\end{align}
and eliminating $d_g,d_d$,
\begin{equation} \label{bovera}
    \frac{b}{a} = -\frac{\omega^{\,2\ell+1}}{(2\ell-1)!!\,(2\ell+1)!!}\,
    \frac{d_d}{d_g}
    = -\frac{\omega^{\,2\mu}}{(2\ell-1)!!\,(2\ell+1)!!}\,\frac{d_d}{d_g} ,
\end{equation}
since $2\ell+1=2\mu$. The power $\omega^{2\mu}$ is thus the cost of the centrifugal
barrier in the flat region, in exactly the same sense that $\omega^{2\nu}$ was the
cost of the throat barrier. It carries no model dependence because the far zone does
not know about the source.

\paragraph{Region II, and collecting the powers.}
What remains is to carry $q$ from one end to the other. This is governed by an
$\omega$-independent transfer matrix
\begin{equation}
    \Tm=\begin{pmatrix}
\Tm_{g+} & \Tm_{g-} \\
\Tm_{d+} & \Tm_{d-}
\end{pmatrix},
\qquad
\left(d_g,d_d\right)^T = \Tm \left(c_+,c_-\right)^T ,
\end{equation}
where the subscripts $g$ and $d$ label the growing solution $r^{\ell+1}$ and the
decaying solution $r^{-\ell}$ respectively. Two properties of $\Tm$ do all the
work below. It is $\omega$-independent, because region II is solved at
$\omega=0$; and it is \emph{real}, because that equation has real coefficients
and both bases, $x^{1/2\pm\nu}$ and $r^{1/2\pm\mu}$, are real. The reality is
what makes the argument of the preceding paragraphs work: it is the reason the
only imaginary quantity in the chain is the $q$ of \eqref{q}, and hence the
reason the transmitted flux is controlled by the throat index alone. Only the
ratio is needed,
\begin{equation} \label{ddodg}
    \frac{d_d}{d_g} = \frac{\Tm_{d+}q + \Tm_{d-}}{\Tm_{g+}q + \Tm_{g-}}
    =\frac{\Tm_{d-}}{\Tm_{g-}}- q \,\frac{\det \Tm}{\Tm_{g-}^2}+{\cal{O}}(q^2),
\end{equation}
which is a M\"obius transformation of $q$, expanded about $q=0$; its derivative
there, $-\det\Tm/\Tm_{g-}^{2}$, is fixed by the Wronskian alone, which is why
$\Tm_{g-}$ is the only entry of $\Tm$ that ever has to be computed. Of the two
terms the first is real and therefore invisible to \eqref{gamma small b}: the
transmission is carried entirely by the $q$ term. The determinant is a ratio of
Wronskians,
\begin{equation}
    \det \Tm = \frac{W_{r_*}\big[x^{1/2+\nu},x^{1/2-\nu}\big]}
                    {W_{r_*}\big[r^{1/2+\mu},r^{1/2-\mu}\big]}
             = \frac{+2\nu}{-2\mu} = -\frac{\nu}{\mu} ,
\end{equation}
both Wronskians being taken with respect to $r_{*}$, which is what the
conservation law refers to. The relative sign is the one place where the two
ends are not symmetric: in the far zone $f\to1$ and $d/dr_{*}\to d/dr$, whereas
in the throat $x=-r_{*}$, so $d/dr_{*}=-d/dx$ and the throat Wronskian changes
sign relative to the naive one in $x$. That sign is not cosmetic --- it is what
makes $\Gamma$ in \eqref{gamma small b} come out positive.
so that the single remaining unknown is $\Tm_{g-}$, which we compute numerically
below.

The three ingredients can now be put side by side. Each is exact, and each belongs
to one region:
\begin{align}
    \frac{b}{a} &= -\frac{\omega^{2\mu}}{(2\ell-1)!!\,(2\ell+1)!!}\,\frac{d_d}{d_g}
    && \text{far zone,\ \ \eqref{bovera}} , \label{chain1}\\[2pt]
    \mathrm{Im}\,\frac{d_d}{d_g} &= -\frac{\det\Tm}{\Tm_{g-}^{2}}\;\mathrm{Im}\,q
    && \text{transition,\ \ \eqref{ddodg}} , \label{chain2}\\[2pt]
    \mathrm{Im}\,q &= \frac{\pi}{\Gamma(1+\nu)\,\Gamma(\nu)}
    \left(\frac{\omega}{2}\right)^{2\nu}
    && \text{throat,\ \ \eqref{q}} . \label{chain3}
\end{align}
Only \eqref{chain1} and \eqref{chain3} carry any $\omega$; \eqref{chain2} is a pure
number. Reading them from the bottom up therefore gives
\begin{equation}
    \Gamma_{s,\ell}\;\propto\;\mathrm{Im}\,\frac{b}{a}\;\propto\;
    \underbrace{\omega^{2\mu}}_{\text{Region III}}\times\underbrace{\omega^{2\nu}}_{\text{Region I}} ,
\end{equation}
one power from each end of the matching, as announced in the introduction. Recall that $\nu$ is sensitive to the radius of the $\AdS_{2}$ throat, which in turn depends on the quadratic term in the Taylor expansion of $f$, see \eqref{f expansion} --- and that is model-dependent. Contrary to properties such as the minimal mass or the maximal temperature, this dependence appears not as a linear prefactor but as an exponent, which makes it more useful for distinguishing between regular black hole models, given that detection of a radiation outburst becomes feasible.

Keeping the constants rather than just the powers, \eqref{gamma small b} gives
\begin{equation} \label{gamma two index}
    \Gamma_{s,\ell}(\omega)=\frac{4\pi^{2}}{\Gamma(1+\mu)^{2}\,\Gamma(\nu)^{2}\,\That^{2}}
    \left(\frac{\omega r_{0}}{2}\right)^{2(\mu+\nu)}\big[1+o(1)\big],
    \qquad \That=\Tm_{g-}\,r_{0}^{\,\mu+\nu},
\end{equation}
which is \eqref{gamma preview}, with the cross-section following from \eqref{eq:sigma}. The symbol $o(1)$ stands for a correction that vanishes as $\omega r_{0}\to0$ and that the matching, carried only to leading order in each region, does not fix: subleading terms are generated at all three ends at once and enter with fractional powers of $\omega r_{0}$ built from $\mu$ and $\nu$, so there is no expansion in integer powers to continue to the next order. Its actual size is read off from figure \ref{fig:verify}(b), where it stays below $0.5\%$ for $\omega r_{0}\lesssim5\times10^{-4}$; only for $\ell=0$ do we know its order, and there it is linear in $\omega r_{0}$, see appendix \ref{app:l0}. The constant $\That$ is obtained numerically by integrating out the growing part of the solution at $\omega=0$; the results are in table \ref{tab:Mhat}. For integer $\ell$ one may use $\Gamma(1+\mu)=(2\ell+1)!!\,\sqrt{\pi}/2^{\ell+1}$ to write \eqref{gamma two index} in the equivalent double-factorial form $\Gamma_{s,\ell}=C_{s,\ell}(\omega r_0)^{2\ell+1+2\nu}$ with $C_{s,\ell}=8\pi/[(2\ell+1)!!^{2}\,2^{2\nu}\Gamma(\nu)^{2}\That^{2}]$.

\subsection{The Dirac field}
\label{sec:dirac}

Written in the form \eqref{gamma two index} the result no longer presupposes that $\ell$ is an integer, and this is what we use for the Dirac field. There the two chiral components obey Chandrasekhar's pair of equations, labelled by $\sigma=\pm1$, and each partner carries its \emph{own} pair of indices,
\begin{equation} \label{dirac}
    \mu_{n}^{(\sigma)} = n-\frac{\sigma}{2}, \qquad
    \nu_{n}^{(\sigma)} = n\,\frac{L_2}{r_0}+\frac{\sigma}{2}, \qquad n=1,2,\dots,
\end{equation}
corresponding to the half-integer value $\ell=n-\tfrac12$. The individual
indices differ between the partners, but their sum does not,
\begin{equation} \label{dirac sum}
    \mu_{n}^{(\sigma)}+\nu_{n}^{(\sigma)} = n\Big(1+\frac{L_{2}}{r_{0}}\Big) ,
\end{equation}
so both give the same exponent $p=2n(1+L_{2}/r_{0})$, as they must. This is a
free check, and a sharper one than it looks: the prefactor of
\eqref{gamma two index} depends on $\mu$ and $\nu$ separately through
$\Gamma(1+\mu)^{2}\Gamma(\nu)^{2}\That^{2}$, so the two partners reach the same
$\Gamma$ only if their individually different indices and their individually
different $\That$ conspire. Both are listed in table \ref{tab:Mhat}; note that
$\mu$ and $\nu$ must be read from the same row as $\That$, since no partner has
$\mu=n$ and $\nu=nL_{2}/r_{0}$ separately.

\begin{table}
    \centering
    \begin{tabular}{|lccccc|}
\hline
field & $s$ & $\ell$ & $\mu$ & $\nu$ & $\That$ \\
\hline
scalar   & $0$            & $0$    & $0.5$ & $0.500000$ & $1$ (exact) \\
scalar   & $0$            & $1$    & $1.5$ & $1.772269$ & $0.310612$  \\
scalar   & $0$            & $2$    & $2.5$ & $2.987108$ & $0.116100$  \\
scalar   & $0$            & $3$    & $3.5$ & $4.194714$ & $0.044689$  \\
photon   & $1$            & $1$    & $1.5$ & $1.772269$ & $0.155297$  \\
\hline
Dirac $\sigma=+1$ & $1/2$ & $n=1$ & $0.5$ & $1.702276$ & $0.393830$ \\
Dirac $\sigma=-1$ & $1/2$ & $n=1$ & $1.5$ & $0.702276$ & $0.184385$ \\
Dirac $\sigma=+1$ & $1/2$ & $n=2$ & $1.5$ & $2.904553$ & $0.155102$ \\
Dirac $\sigma=+1$ & $1/2$ & $n=3$ & $2.5$ & $4.106829$ & $0.061084$ \\
\hline
    \end{tabular}
    \caption{Numerically obtained values of the dimensionless factor $\That$ of
    \eqref{gamma two index}, together with the two indices that fix the exponent
    $p=2(\mu+\nu)$. Each row is self-contained: $\mu$, $\nu$ and $\That$ belong
    together and must be substituted into \eqref{gamma two index} as a set. For
    the Dirac field $n$ is the eigenvalue of the angular operator, corresponding
    to $\ell=n-\tfrac12$, and $\sigma$ labels the Chandrasekhar partner, whose
    indices are given by \eqref{dirac}; the two $n=1$ rows have different $\mu$,
    $\nu$ and $\That$ and yet the same $\Gamma$, which is the check described
    below \eqref{dirac sum}.}
    \label{tab:Mhat}
\end{table}

\section{Numerical verification}
\label{sec:numerics}

\begin{figure}[tbp]
    \centering
    \includegraphics[width=\linewidth]{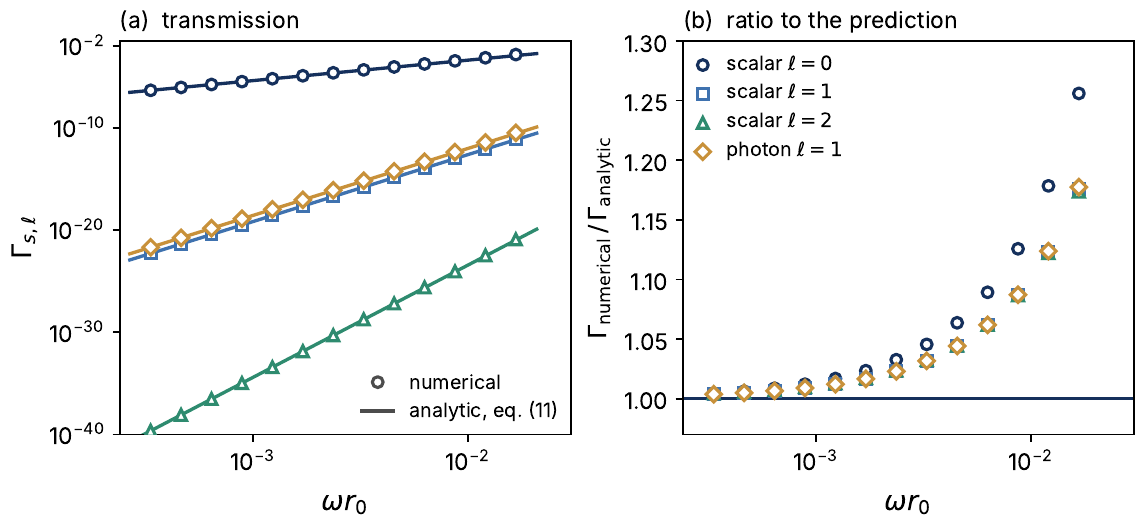}
    \caption{(a) Greybody factors from direct numerical integration of
    \eqref{eq:master} (markers), against the prediction \eqref{gamma two index}
    with the $\That$ of table \ref{tab:Mhat} (lines), over nearly forty orders of
    magnitude. Nothing in this figure is fitted. (b) The same comparison as a
    ratio; the line at unity is the prediction, not a fit to the markers. The
    departure is the leading correction to the matched expansion, and is below
    $0.5\%$ for $\omega r_{0}\lesssim5\times10^{-4}$.}
    \label{fig:verify}
\end{figure}

To verify the results, one can perform a numerical integration; the notebooks that
carry it out are deposited with this paper (see the data availability statement).
We work in units with $\lambda=1$, so that frequencies are measured in units of $\lambda^{-1}$, and solve the equations in terms of the variable $r_{*}$. We choose the incoming wave near the horizon by specifying the derivative at the inner boundary. We solve two differential equations, \eqref{eq:master} for $\psi$ and the defining equation for $r$, with the following initial conditions
\begin{align}
r(r^*_{\rm in}) &= r_0 + L_2^2/|r^*_{\rm in}|, \\
\psi(r^*_{\rm in}) &= e^{-i \omega r^*_{\rm in}},\\
\psi'(r^*_{\rm in}) &= - i \omega\, e^{-i \omega r^*_{\rm in}} .
\end{align}
We begin the numerical integration at $r^*_{\rm in}=-100/\omega$, which seems sufficient for our purposes. We then integrate numerically out to $r^*_{\rm out}=100/\omega$, and in this outer region we fit the solution using the ansatz
\begin{equation}
    \Gamma = C\,(\omega r_0)^p\, e^{\,b_1 (\omega r_0) + b_2 (\omega r_0)^2},
\end{equation}
and use $\omega r_0 = 1/300,\ 1/500,\ 1/700,\ 1/1000,\ 1/1500,\ 1/2000$. The exponential factor is an empirical device for absorbing the leading departure
from a pure power law across this window; it is not derived, and for $\ell>0$ that
departure is not analytic in $\omega r_{0}$, so the fitted $b_1$ and $b_2$ should
not be read as expansion coefficients. Table \ref{tab:results} compares the fitted
and predicted values: the exponents agree to within $2.4\times10^{-4}$ in absolute
terms and the prefactors to a few tenths of a per cent. Figure \ref{fig:verify}
makes the same comparison without fitting anything.

The Dirac field is checked separately, by integrating both Chandrasekhar
partners. For $n=1$ the predicted exponent is $p=2(1+L_{2}/r_{0})=4.404553$ and
the predicted prefactor, from either row of table \ref{tab:Mhat}, is
$C=18.516$. The $\sigma=+1$ partner returns $p_{\rm fit}=4.40434$ and
$C_{\rm fit}=18.4867$, the $\sigma=-1$ partner $p_{\rm fit}=4.40434$ and
$C_{\rm fit}=18.4856$ --- the same transmission from two different pairs of
indices and two different $\That$, as \eqref{dirac sum} requires.

\begin{table}
    \centering
    \small
    \begin{tabular}{|llcccc|}
\hline
field & $\ell$ & $p_{\rm analytic}$ & $p_{\rm fit}$ & $C_{\rm analytic}$ & $C_{\rm fit}$ \\
\hline
scalar & $0$ & $2$ & $2.00024 \pm 0.000015$ & $4$ & $4.007536 \pm 0.00041$ \\
scalar & $1$ & $6.544538$ & $6.544415 \pm 0.000017$ & $2.903$ & $2.903166 \pm 0.00034$ \\
scalar & $2$ & $10.97422$ & $10.97414 \pm 0.00001$ & $0.03375$ & $0.03377308 \pm 0.0000024$ \\
photon & $1$ & $6.544538$ & $6.544383 \pm 0.000021$ & $11.615$ & $11.60992 \pm 0.0017$ \\
\hline
    \end{tabular}
    \caption{Comparison of theoretical predictions and numerical results for the
    scaling parameters. The quoted uncertainties are the standard errors of the
    least-squares fit alone. They do not include the systematic from the assumed
    form of the correction factor, which is the larger effect here: the residual
    offsets of order $10^{-4}$ in $p$ measure that systematic rather than any
    disagreement with \eqref{gamma two index}, and they should not be read as
    standard deviations.}
\label{tab:results}
\end{table}

\section{Conclusion}

Regular black holes are a rather general prediction of various theories beyond the general theory of relativity. While the standard theory predicts the formation of a perfect singularity as a final state of unrestricted matter collapse, different theories claim that instead the complete collapse is avoided and one is left with a regular remnant. Such a remnant has a vanishing Hawking temperature and therefore such microscopic black holes, perhaps formed shortly after the Big Bang, are an interesting dark matter candidate.

Many properties of such minimal black holes, such as their radius or mass, are proportional to the fundamental scale. That means that if such objects were detected, perhaps indirectly, just by measuring those properties one would not be able to distinguish between those theories.

In this paper we propose a measurable property, the greybody factor, whose scaling depends significantly on a distinctive property of the models --- the quadratic coefficient of the near-horizon expansion of the $f(r)=-g_{00}(r)$ metric tensor component, the zeroth and first derivatives both vanishing at the horizon of an extremal black hole. Because the model dependence sits in an exponent, it can in principle be read off from the shape of a spectrum without independent knowledge of the fundamental scale.

We computed the greybody factors, both the scaling powers and numerical prefactors, by solving the master equation in three distinct regions and gluing the solutions together, focusing on the ratio of the coefficients that gives the greybody factors. We have verified the results numerically for the scalar, Maxwell and Dirac test
fields at small values of the angular momentum. The gravitational case is not
included: an $s=2$ perturbation of a matter-supported horizon does not decouple
into a single Regge--Wheeler equation, as discussed below \eqref{mu}.

Two directions are left for future work. The first is the linear stability of the degenerate horizon itself: extremal horizons are known to support the Aretakis conserved charges and the associated transverse-derivative growth \cite{Aretakis:2011ha,Lucietti:2012sf}, and whether the matter-supported regular horizons considered here inherit this behaviour requires the coupled gravitational and matter perturbation equations, which we do not derive here. The second is the original motivation, namely to understand whether the extremal microscopic black holes would have detectable astronomical behaviour if the fundamental scale were considerably larger than is currently considered --- the standard assumption is that the fundamental scale is the Planck length. However, using standard experiments and observations, we can currently only set the upper bound $\ell_{\rm fund} \le 10^{-20}\,\mathrm{m}$.

\appendix

\section{\texorpdfstring{The $\ell=0$ case}{The l=0 case}}
\label{app:l0}

The monopole can be treated by a slightly different route, which leads to the standard result \eqref{gamma zero} and serves as a check that the three-region matching is being done correctly. Since the answer is known, we present it separately from the main line of argument.

\subsection{Near horizon}
Near the horizon we take $u=r-r_0$ as a small expansion parameter. The following parameter with the dimension of length appears repeatedly:
\begin{equation} \label{c def}
    c= 2 L_2^2 / r_0 \approx 9.78\, \lambda .
\end{equation}
The numerical value holds only for this model; other models would have a different numerical factor. The wave equation takes the form
\begin{equation} \label{wave equation l0}
    \frac{d^{2}\psi}{dx^{2}}+\Big[\omega^{2}-\frac{c}{x^{3}}\Big]\psi=0
\qquad\Longrightarrow\qquad
\psi_{zz}+\Big[1-\frac{\varepsilon}{z^{3}}\Big]\psi=0
\end{equation}
where we have denoted $x=-r_*$ for the sake of convenience and reexpressed the equation in dimensionless form using $z=\omega x$ and $\varepsilon = \omega c$. Near the horizon $x \approx \infty$, which makes the potential term small. This holds for
\begin{equation}
    x \gg \left(c/\omega^2\right)^{1/3}.
\end{equation}
For $\omega=0$ this equation could be solved using Bessel functions exactly. For $\omega > 0$ we use the standard iterative approach of the Jost function
\begin{equation}
     \psi(x)=e^{i\omega x}+\frac1\omega\int_x^\infty\sin\big[\omega(s-x)\big]\,\frac{c}{s^3}\,\psi(s)\,ds .
\end{equation}
Expressing the $\sin$ using $\exp$ we obtain the first correction term
\begin{equation}
    \sin(z'-z)\,e^{iz'}=\frac{e^{i(2z'-z)}-e^{iz}}{2i}
\qquad\Longrightarrow\qquad
\psi^{(1)}=\frac{\varepsilon}{2i}\Big[e^{-iz}J(z)-\frac{e^{iz}}{2z^{2}}\Big],
\end{equation}
where $J(z)\equiv\int_z^\infty\frac{e^{2iz'}}{z'^{3}}\,dz'$. Deep in the throat, $z\gg1$, this can be approximated as
\begin{equation}
    \psi^{(1)}=e^{iz}\Big[\frac{\varepsilon}{4z^{3}}+\frac{i\varepsilon}{4z^{2}}\Big] ,
\end{equation}
while on the outer end, $z\ll1$, it goes as
\begin{equation}
    e^{-iz}J-\frac{e^{iz}}{2z^{2}}=\frac{i}{z}+2\ln z+\text{const}
\qquad\Longrightarrow\qquad
 \psi^{(1)}=\varepsilon\Big[\frac{1}{2z}-i\ln z+\mathcal{O}(1)\Big] .
\end{equation}
The constant left inside the $\mathcal{O}(1)$ is not zero. Carrying the
integrations by parts through gives the first iterate exactly as
$\psi^{(1)}=\varepsilon\big[e^{iz}/2z+i\,e^{-iz}E_{1}(-2iz)\big]$, and since
$E_{1}(-2iz)=-\gamma_{E}-\ln(2z)+i\pi/2+\mathcal{O}(z)$ as $z\to0^{+}$,
\begin{equation} \label{Kconst}
    K=-\frac{\pi}{2}+i\Big(\frac12-\gamma_{E}-\ln 2\Big)=-1.570796-0.770363\,i .
\end{equation}
We keep it, since it is the same order in $\varepsilon$ as the $\ln(\omega x)$ term
and cannot be discarded with the $\mathcal{O}(\varepsilon^{2})$ remainder. Expanded,
the solution is
\begin{equation} \label{psi1}
    \psi_{I}=1+i\omega x - \frac{\omega^2 x^2}{2} - \frac{i \omega^3 x^3}{6} +\frac{L_{2}^{2}}{r_{0}x}-\frac{2i\omega L_{2}^{2}}{r_{0}}\ln(\omega x)+\varepsilon K+\mathcal{O}(\varepsilon z) .
\end{equation}

\subsection{Transition region}

In this region --- and only for $\ell=0$ --- we can take advantage of the fact that the radial equation is a total derivative if we set $\omega=0$,
\begin{equation}
    \frac{1}{r^{2}}\frac{d}{dr}\Big(r^{2}f\frac{d\phi}{dr}\Big)=0
\;\Longrightarrow\;
r^{2}f\phi'=C_{2}
\;\Longrightarrow\;
 \phi=C_{1}+C_{2}\,I(r),
\end{equation}
\begin{equation}
    I(r)\equiv-\int_r^\infty\frac{dr'}{r'^{2}f(r')},
\end{equation}
where $\psi = r \phi$. Of course $\omega > 0$ in general, but in the transition region the effective potential reaches a maximum, and that makes the frequency term more negligible than in the other regions. We then turn $\omega$ back on as a perturbation. At the near-horizon side of the region the two solutions can be approximated as
\begin{equation}
    \psi_1 = r_0, \qquad \psi_2 = -x/r_0 .
\end{equation}

We now put those into \eqref{wave equation l0} and consider the terms $\omega^2$ and $-c/x^3$ as two different perturbations, searching for a solution of the form $\psi+\delta$. Solving for $\delta$ in each case gives two solutions with yet unspecified factors $\alpha, \beta$:
\begin{equation} \label{psi2}
    \psi_{II} = \alpha \left( r_0 + \frac{L_2^2}{x} - \frac{\omega^2x^2r_0}{2}\right) + \beta \left(-\frac{x}{r_0} + \frac{c}{r_0} \ln x + \frac{\omega ^2 x^3}{6 r_0}\right).
\end{equation}

\subsection{Far region}

The far region is easy to solve, as in this regime the geometry is that of flat Minkowski space, $f=1$. The solutions are
\begin{equation}
    \frac{1}{r^{2}}\big(r^{2}\phi'\big)'+\omega^{2}\phi=0
\qquad\Longrightarrow\qquad
\psi_{\rm III}=\frac{a}{\omega}\sin\omega r-\frac{b}{\omega}\cos\omega r.
\end{equation}
At the inner end of the region this goes as
\begin{equation} \label{psi3}
  \psi_{\rm III}\;\to\;a\,r-\frac{b}{\omega},
\end{equation}
while at the outer end it behaves as
\begin{equation}
    \psi_{\rm III}=\frac{a}{\omega}\frac{e^{i\omega r}-e^{-i\omega r}}{2i}-\frac{b}{\omega}\frac{e^{i\omega r}+e^{-i\omega r}}{2}
=A_{\rm in}e^{-i\omega r}+A_{\rm out}e^{+i\omega r},
\end{equation}
so that the in and out amplitudes are
\begin{equation} \label{amps l0}
A_{\rm in}=\frac{ia-b}{2\omega},\qquad A_{\rm out}=-\frac{ia+b}{2\omega}.
\end{equation}

\subsection{Matching}

By comparing \eqref{psi2} and \eqref{psi3} we obtain
\begin{equation}
    a=\alpha, \qquad b = \beta \omega.
\end{equation}
Comparing \eqref{psi1} and \eqref{psi2} gives six coefficient conditions for two
unknowns, so the system is overdetermined. The $x^{-1}$ and $x$ rows fix
\begin{equation} \label{alphabeta}
    \alpha = r_0^{-1}, \qquad \beta = -i\omega r_0 ,
\end{equation}
after which the $x^{2}$, $x^{3}$ and logarithmic rows hold identically. The
constant row does not: it leaves a residual $\omega c\,[K-i\ln(\omega x_{\rm ref})]$,
where $x_{\rm ref}$ is the scale implicit in the $\ln x$ of \eqref{psi2}. This is
not an inconsistency of the leading expansion, since both $\omega K$ and
$\omega\ln(\omega x_{\rm ref})$ vanish as $\omega\to0$, but it is the same order as
the first correction to $\Gamma_{0,0}$. The second static solution in \eqref{psi2}
is moreover fixed only up to a multiple of the first, and that freedom is settled by
$I(r)\to0$ at infinity rather than by the matching here, so going beyond leading
order requires both to be tracked together with the far region.
Putting everything together, the value of the coefficients propagates from the horizon to the outer regions, yielding
\begin{equation}
    A_{\rm in} = \frac{i}{2 \omega r_0} \left(1+\omega^2 r_0^2 \right), \qquad A_{\rm out}= \frac{i}{2}\left( \omega r_0 - \frac{1}{\omega r_0}\right),
\end{equation}
and plugging this into \eqref{gamma} gives
\begin{equation}
    \Gamma_{0,0} = 4 \omega^2 r_0^2\,\big[1+{\cal{O}}(\omega r_0)\big],
\end{equation}
the relative correction being linear rather than quadratic in $\omega r_{0}$, for
the reason just given. The amplitudes displayed above carry no linear term
themselves --- taken literally they would give
$4\omega^{2}r_{0}^{2}/(1+\omega^{2}r_{0}^{2})^{2}$, whose relative correction is
$-2\omega^{2}r_{0}^{2}$ --- and that is exactly the point: the
$\mathcal{O}(\omega r_{0})$ term is the piece the unresolved constant row would
supply, so the closed rational expression is an artefact of keeping some
subleading terms and not others, and must not be mistaken for the subleading
answer. The direct integration below settles which is right. Direct integration of \eqref{eq:master} gives
$\Gamma_{0,0}/4(\omega r_0)^{2}-1=13.83\,(\omega r_0)$, constant to four figures over
$3\times10^{-4}\le\omega r_0\le1.2\times10^{-3}$; reproducing that coefficient is a
test of any subleading treatment. In the limit one recovers the standard
cross-section,
\begin{equation}
    \sigma_{0,0} = \frac{\pi}{\omega^2}\Gamma_{0,0} = 4 \pi r_0^2 = A_H .
\end{equation}

\section*{Data availability statement}

No new experimental or observational data were created or analysed in this study.
All numerical results reported here --- the values of $\That$ in table
\ref{tab:Mhat}, the fitted parameters in table \ref{tab:results}, and the data
underlying figures \ref{fig:regions} and \ref{fig:verify} --- were generated by the
Mathematica notebooks described in section \ref{sec:numerics}, which are openly
available at \href{https://doi.org/10.5281/zenodo.24757211}{doi:10.5281/zenodo.24757211}.
%
% If you would rather not deposit, IOP will accept a reasoned alternative, but they
% are tightening on this. The weaker fallback is:
%   The code that generates the results of this paper is available from the author
%   upon reasonable request.
%
\acknowledgments The author thanks M. Hrmo for numerous discussions on the
matching procedure and the numerical checks. This research was supported by
VEGA 1/0604/26, \textit{Quantum structures of space-time}. The author would also like to acknowledge the contribution of COST Action
CA23130, \textit{Bridging high and low energies in search of quantum gravity},
and COST Action CA21109, \textit{Cartan geometry, Lie, Integrable Systems,
quantum group Theories for Applications}.

\bibliographystyle{iopart-num}
\bibliography{references}

\end{document}